\documentclass[aps,prl,twocolumn,superscriptaddress,floatfix,nofootinbib]{revtex4-2}

\usepackage{graphicx}
\usepackage{amsmath}
\usepackage{bm}
\usepackage{hyperref}
\usepackage[dvipsnames]{xcolor}
\hypersetup{
    colorlinks=true,
    citecolor=blue,
    linkcolor=blue,
    filecolor=blue,      
    urlcolor=blue,
    pdftitle={Overleaf Example},
    pdfpagemode=FullScreen,
    }

\newcommand{\revision}[1]{\textcolor{black}{#1}}

\begin{document}

\title{Anomalous disappearance of the superconductivity under high pressure\\
in an electron-doped cuprate superconductor Pr$_{1.85}$Ce$_{0.15}$CuO$_4$}

\author{Hinako Murayama}\thanks{These authors contributed equally to this work.}
\affiliation{RIKEN Center for Emergent Matter Science (CEMS), Wako 351-0198, Japan}
\affiliation{Department of Physics, Kyushu University, Fukuoka 819-0395, Japan}
\author{Jean-Baptiste Mor\'ee}\thanks{These authors contributed equally to this work.}
\affiliation{RIKEN Center for Emergent Matter Science (CEMS), Wako 351-0198, Japan}
\author{Chieko Terakura}
\affiliation{RIKEN Center for Emergent Matter Science (CEMS), Wako 351-0198, Japan}
\author{Yukako Fujishiro}
\affiliation{RIKEN Center for Emergent Matter Science (CEMS), Wako 351-0198, Japan}
\affiliation{Department of Applied Physics, The University of Tokyo, Tokyo 113-8654, Japan}
\affiliation{Institute of Engineering Innovation, The University of Tokyo, Tokyo 113-8656, Japan}
\affiliation{RIKEN Pioneering Research Institute (PRI), Saitama 351-0198, Japan}
\author{Yoshio Kaneko}
\affiliation{RIKEN Center for Emergent Matter Science (CEMS), Wako 351-0198, Japan}
\author{Hajime Sagayama}
\affiliation{Institute of Materials Structure Science, High Energy Accelerator Research Organization, Tsukuba 305-0801, Japan}
\affiliation{Nagoya University Synchrotron Radiation Research Center (NUSR), Nagoya University, Nagoya 464-8603, Japan}
\affiliation{Graduate School of Engineering, Nagoya University, Nagoya 464-8603, Japan}
\author{Daisuke Okuyama}
\affiliation{Institute of Materials Structure Science, High Energy Accelerator Research Organization, Tsukuba 305-0801, Japan}
\author{Satoshi Nakano}
\affiliation{National Institute for Materials Science (NIMS), Tsukuba, Ibaraki 305-0044, Japan}
\author{Masaki Gen}
\affiliation{RIKEN Center for Emergent Matter Science (CEMS), Wako 351-0198, Japan}
\affiliation{Institute for Solid State Physics, The University of Tokyo, Kashiwa 277-8581, Japan}
\author{Taka-hisa Arima}
\affiliation{RIKEN Center for Emergent Matter Science (CEMS), Wako 351-0198, Japan}
\affiliation{Department of Advanced Materials Science, The University of Tokyo, Kashiwa 277-8561, Japan}
\author{Ryotaro Arita}
\affiliation{RIKEN Center for Emergent Matter Science (CEMS), Wako 351-0198, Japan}
\affiliation{Department of Physics, The University of Tokyo, Tokyo 113-0033, Japan}
\author{Yoshinori Tokura}
\affiliation{RIKEN Center for Emergent Matter Science (CEMS), Wako 351-0198, Japan}
\affiliation{Department of Applied Physics, The University of Tokyo, Tokyo 113-8656, Japan}
\affiliation{Tokyo College, The University of Tokyo, Tokyo 113-8656, Japan}

\date{\today}

\begin{abstract}
The pressure dependence of the superconducting transition temperature $T_c$
offers valuable insight into unconventional pairing mechanisms.
\revision{Here, we report an anomalous pressure dependence of $T_c$ in the electron-doped
cuprate Pr$_{1.85}$Ce$_{0.15}$CuO$_4$, measured up to 20~GPa, with two main
features: (a) a rapid suppression of $T_c$ and the complete disappearance of
superconductivity at 17~GPa, in sharp contrast with the weak pressure dependence
of $T_c$ observed in Nd$_{1.85}$Ce$_{0.15}$CuO$_4$ in the same pressure region,
and (b) a dome-shaped enhancement of $T_c$ between 8 and 11~GPa.
Synchrotron X-ray diffraction shows that neither feature is accompanied by a
structural transition.
These results suggest that differences in the strength of electronic correlations may play an important role in the contrasting pressure responses of the two compounds.}
\end{abstract}

\maketitle

Unconventional pairing mechanisms often result in unusual changes of the
superconducting transition temperature $T_c$ as a function of parameters such as
magnetic field~\cite{Ran2019,Ran2019b,Sheikin2001,Levy2005,Aoki2009,Hasselbach1989,Radovan2003,Bianchi2003,Singleton2000,Balicas2001,Kasahara2020},
doping~\cite{Chang2012,Cao2018,Zhou2025,Iimura2012,Hiraishi2014}, and
pressure~\cite{Yuan2003,Sun2016,Deng2019}.
While most of conventional BCS superconductors show a weak, linear
pressure-induced reduction in $T_c$, strongly correlated superconductors often
exhibit a nonmonotonic pressure dependence of $T_c$.
In high-$T_c$ cuprate superconductors, hydrostatic pressure compresses the square
lattice formed by Cu atoms in the CuO$_2$ plane, and also compresses the block
layer between two CuO$_2$ planes.
This significantly alters hoppings between neighboring Cu sites and interactions
between electrons on the same Cu site, leading to nonmonotonic pressure
dependence of $T_c$~\cite{Moree2024}.
Therefore, the experimental investigation on the effect of pressure gives
important clues to understanding the microscopic mechanisms of strongly
correlated unconventional superconductivity.

In hole-doped high-$T_c$ cuprate superconductors, pressure sometimes causes a
great enhancement of $T_c$ in optimally doped samples; in
HgBa$_2$Ca$_2$Cu$_3$O$_{8+\delta}$, $T_c$ (as ensured by zero resistivity)
increases from 130~K to 153~K by applying 20~GPa~\cite{Takeshita2013,Yamamoto2015}.
Recent numerical studies~\cite{Moree2024,Moree2022,Schmid2023} provide a
comprehensive understanding of these pressure effects by deriving \revision{an
\textit{ab initio} low-energy effective extended Hubbard Hamiltonian with one
antibonding Cu$3d_{x^2-y^2}$/O$2p_\sigma$ orbital centered on each Cu atom.
They show that $T_c$ of optimally hole-doped cuprates is governed almost entirely
by the nearest-neighbor hopping amplitude $t_1$ and the correlation strength
$u = U/t_1$, where $U$ is the onsite effective Coulomb repulsion, irrespective of
the material-dependent long-range hoppings and interactions.
This scaling is consistent with the Uemura relation $T_c \sim n_s/m^*$
\cite{Uemura1989} for optimally hole-doped cuprates (where $m^*$ is the effective mass and $n_s$ is the superfluid density), which also holds for optimally electron-doped cuprates although with a
proportionality constant about four times smaller~\cite{Li2019}.}

In contrast to dramatic pressure dependence of $T_c$ in hole-doped cuprates,
it was reported~\cite{Murayama1989,Schirber1989,Beille1991} that $T_c$ weakly
decreases under pressure in the optimally electron-doped cuprate
Nd$_{1.85}$Ce$_{0.15}$CuO$_4$ (NCCO).
While this feature has been regarded as a key distinction from the hole-doped
compounds, several important questions remain open: (i) whether all
electron-doped compounds exhibit similarly weak pressure dependence, (ii) what is
the underlying mechanism governing this behavior in electron-doped compounds, and
(iii) whether this mechanism is distinct from or shared with that in hole-doped
systems.

In this Letter, we report an unexpected suppression of superconductivity in
Pr$_{1.85}$Ce$_{0.15}$CuO$_4$ (PCCO) under pressures up to 20~GPa, with two main
features: \revision{(a) $T_c$ is rapidly suppressed with increasing pressure and
superconductivity disappears at 17~GPa, in sharp contrast with the weak pressure
dependence of $T_c$ observed in NCCO below 20~GPa; and (b) a dome-shaped
enhancement of $T_c$ appears between 8 and 11~GPa.
Our synchrotron X-ray diffraction measurements show that neither feature is
accompanied by a structural transition, so that both must be of electronic
origin.
We then discuss
one possible
scenario for the contrast between PCCO and NCCO.}

\begin{figure*}[t]
\centering
\includegraphics[width=0.7\linewidth]{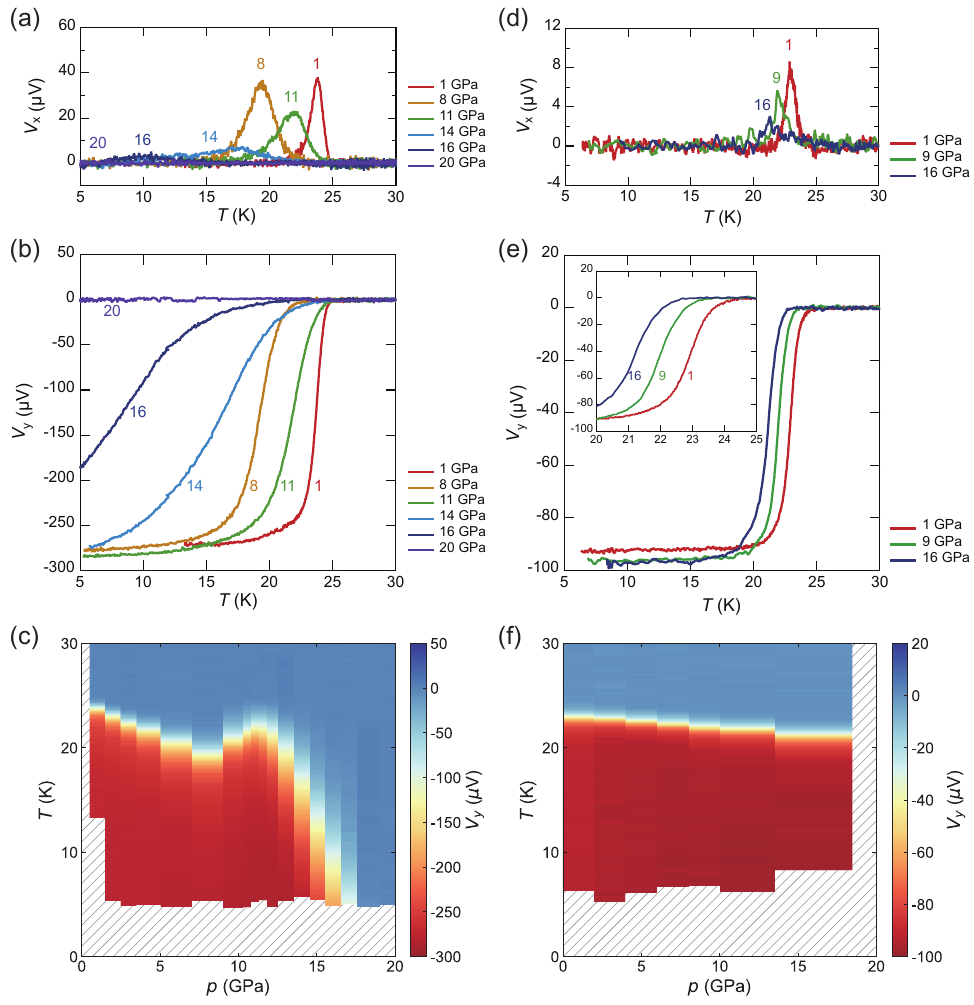}
\caption{\label{fig:ac}\revision{
The AC magnetic susceptibility and contrasting pressure dependence of superconducting transition temperature $T_c$ for Pr$_{1.85}$Ce$_{0.15}$CuO$_4$ (PCCO) and Nd$_{1.85}$Ce$_{0.15}$CuO$_4$ (NCCO).
(a) $V_x\propto\chi_s''$ as a function of temperature, (b) $V_y\propto\chi_s'$ as a function of temperature, and (c) color plot of $V_y$ as a function of temperature and pressure, for PCCO. 
The panels (d), (e), and (f) correspond to (a), (b), and (c) respectively, but for NCCO.
The inset in (e) shows the magnified view around the transition temperature. Gray hashed areas show the temperature region where $V_y$ was not measured.
}
}
\end{figure*}

\textit{Experimental methods} ---
NCCO and PCCO samples were prepared using the laser floating zone method \revision{ as
detailed in the Supplemental Material (SM)~\cite{Supplementary}.}
The as-grown samples were annealed in a reducing atmosphere (Ar with 20~ppm
O$_2$) at 930~$^\circ$C, followed by oxygen annealing at 500~$^\circ$C.
AC magnetization was measured for an NCCO single crystal and a
multidomain piece of PCCO under pressure.
Two coils were wound around the sample, which was then placed in a semi-sintered
MgO gasket together with APIEZON N grease as pressure-transmitting medium.
Pressure was applied up to 20~GPa with a cubic anvil cell; our cubic anvil cell
exhibits excellent hydrostaticity under applied pressure~\cite{Yamamoto2015}.
For AC magnetization measurement, AC current was applied to a primary
coil, and the induced voltage in the secondary coil was measured using a lock-in
amplifier.
Resistivity measurements were also carried out on single crystals of NCCO and
PCCO using a cubic anvil cell.
The structure of PCCO was determined at room temperature under pressures up to
30~GPa by synchrotron X-ray diffraction at BL-8A of the Photon Factory, KEK,
Japan.
A sample from the same batch as the multidomain PCCO sample used for AC
magnetization measurements was crushed into powder and loaded into a diamond
anvil cell together with ruby balls for pressure calibration via fluorescence.
Helium was used as the pressure-transmitting medium~\cite{Takemura2001}.
The collected diffraction patterns were analyzed using the Rietveld refinement
program GSAS-II~\cite{Toby2013}.

\textit{Pressure dependence of $T_c$} ---
Figures~\ref{fig:ac}(a)--(c) show the AC magnetization of PCCO, and
Figs.~\ref{fig:ac}(d)--(f) present that of NCCO.
The signals $V_x$ and $V_y$ are proportional to the imaginary and real parts of
the AC magnetic susceptibility of the sample $\chi_s = \chi_s' + i\chi_s''$,
respectively~\cite{Supplementary}.
In PCCO, $T_c \sim 25$~K at ambient pressure, and it decreases by $\sim 6$~K at
8~GPa as shown in Figs.~\ref{fig:ac}(a)--(b).
However, the superconductivity surprisingly recovers to $\sim 22$~K at 11~GPa,
where the onset temperature becomes comparable to that at ambient pressure.
Compared to 8~GPa, the peak center of $V_x$ at 11~GPa is clearly shifted to
higher temperature, and the entire $V_y$ transition curve also locates at higher
temperature.
\revision{The full evolution of the transition, measured at eighteen pressures between 1
and 20~GPa, is resolved in Fig.~S6 of the SM~\cite{Supplementary}: the peak of $V_x$ shifts
monotonically to lower temperature up to 8~GPa, moves back to higher temperature
between 10 and 11.5~GPa, and then broadens and weakens rapidly, becoming
undetectable above 17~GPa.}
Above 11~GPa, $T_c$ is strongly suppressed, and at 20~GPa, no signature of superconducting
transition is observed down to 5~K.
Figure~\ref{fig:ac}(c) shows a color plot of $V_y$ as a function of temperature
and pressure.
The suppression of $T_c$ exhibits a dome-like shape rather than a linear shape,
with an additional dome-like enhancement with a local maximum at 11.5~GPa.
On the other hand, in NCCO, $T_c$ decreases nearly linearly with pressure by only
about 2~K even at 16~GPa, as shown in Figs.~\ref{fig:ac}(d)--(f), in accord with
previous transport studies~\cite{Murayama1989,Schirber1989,Beille1991}, \revision{thereby
providing bulk-sensitive evidence of the weak pressure dependence of
superconductivity in NCCO.}
This contrasting pressure dependence of $T_c$ is also evident in resistivity
(Figs.~S9 and S10 in the SM~\cite{Supplementary}).

\begin{figure}[t]
\centering
\includegraphics[width=1\columnwidth]{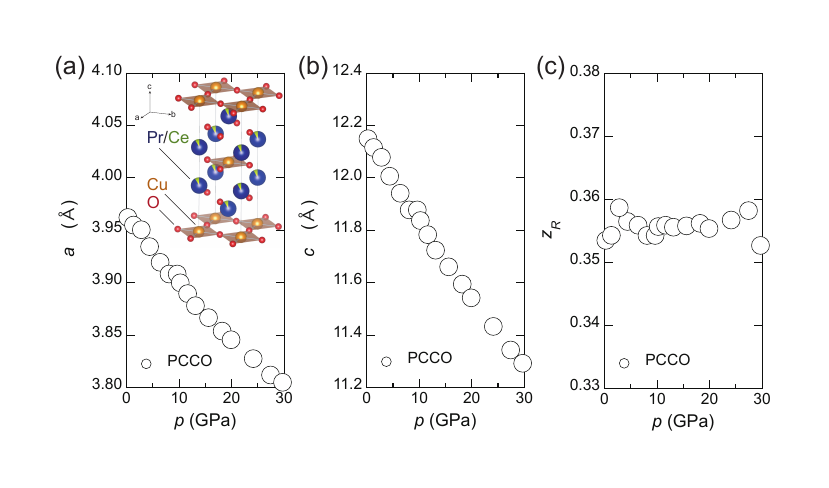}
\caption{\label{fig:lattice}Pressure ($p$) dependence of lattice parameters, as determined by the diffraction
measurements \revision{at room temperature for PCCO}. The inset to (a) shows the crystal structure ($T'$-phase) of PCCO.}
\end{figure}

\revision{\textit{Absence of a structural origin} ---
The nonmonotonic} pressure dependence of $T_c$ in PCCO does not arise from a
structural transition.
First, the lattice parameters measured at room temperature decrease nearly
linearly under pressure without a significant structural modification.
As shown in Figs.~\ref{fig:lattice}(a)--(c) (open circles), under an applied
pressure of \revision{30~GPa}, the lattice constants $a$ and $c$ decrease by \revision{4.0\% and
7.1\%}, respectively.
The fractional coordinate of the lanthanide ion $z_R$ for PCCO remains nearly
unchanged within statistical error up to \revision{30~GPa}.
Second, our superconducting PCCO sample is always in the $T'$ structural phase,
\revision{in which the inter-layer oxygen is located directly above the in-plane oxygen as
seen in the inset of Fig.~\ref{fig:lattice}(a).
This differs from the $T$ phase (La$_2$CuO$_4$-type) in which the inter-layer
oxygen is above the in-plane copper.
A structural $T' \rightarrow T$ phase transition occurs in Pr$_2$CuO$_4$ at
15~GPa~\cite{Wilhelm2000}.
In undoped $R_2$CuO$_4$ ($R$ = rare earth), the $T' \rightarrow T$} transition
pressure shows a linear correlation with the tolerance
factor~\cite{Wilhelm1996,Wilhelm1998} (see Fig.~S1 in the SM~\cite{Supplementary}).
Although this suggests that \revision{the $T' \rightarrow T$ transition occurs} at
$\sim 18$~GPa in PCCO, all the X-ray diffraction peaks in the present study are
identified as $T'$-phase up to \revision{30~GPa} (Fig.~S3 in the SM~\cite{Supplementary}).
This \revision{contradicts a previous study~\cite{Rotundu2013} which reports that the
$T' \rightarrow T$ transition occurred} at a pressure as low as $\sim 2$~GPa in
PCCO.
This discrepancy suggests that cerium substitution and oxygen vacancies may
severely affect the $T' \rightarrow T$ transition pressure. 

\revision{\textit{The dome-shaped enhancement} ---
We now examine more closely the second anomalous feature, the recovery of $T_c$
between 8 and 11.5~GPa, which amounts to $\sim 5$~K and brings the onset
temperature back to a value comparable to that at ambient pressure.
Since a degradation of the sample would broaden the transition without shifting
its onset to higher temperature, the simultaneous shift of both the $V_x$ peak
and the entire $V_y$ curve to higher temperature indicates that the enhancement
is intrinsic rather than an artifact of transition broadening.
Moreover, the lattice constants vary smoothly and the $T'$ phase is retained
throughout this pressure range [Figs.~\ref{fig:lattice}(a)--(c)], so that the
enhancement is not accompanied by any structural change and must be of electronic
origin.
Possible microscopic origins are discussed below and in the SM~\cite{Supplementary}.}

\begin{figure*}[t]
\centering
\includegraphics[width=0.8\linewidth]{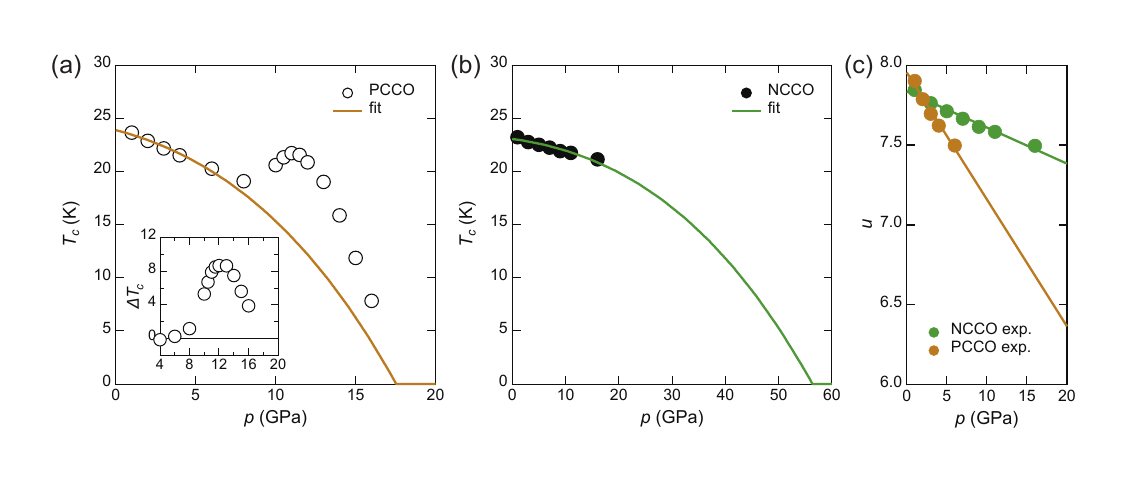}
\caption{\label{fig:tc}Pressure dependence of the experimental $T_c$ for (a) PCCO and (b) NCCO.
$T_c$ is determined from the mid-point of the superconducting transition in the
AC susceptibility measurements.
The solid curves represent $T_c$ calculated using Eq.~(\ref{eq:tc}) with the
effective correlation strength $u$ inferred from the experimental $T_c$ in the
range 1--6~GPa and extrapolated linearly to higher pressures.
\revision{The inset in (a) shows the difference $\Delta T_c$ between the experimental $T_c$
and the fitted curve.
(c) Pressure dependence of $u$ inferred from the experimental $T_c$ using Eq.~(\ref{eq:tc}) (circles; the
solid lines are linear fits to the inferred values).}}
\end{figure*}

\revision{
\textit{A possible scenario for pressure dependence of $T_c$} ---
Having established that the anomalous pressure dependence of $T_c$ is not driven by a structural transition, we next explore its possible electronic mechanism by examining the pressure evolution of the low-energy effective Hamiltonian.
}

\revision{
The material dependence of $T_c$ among optimally hole-doped cuprate superconductors, ranging from about 10 K to 138 K at ambient pressure and up to 166K under pressure~\cite{Yamamoto2015}, has been investigated in detail on the basis of {\it ab initio} low-energy effective Hamiltonians in Ref.~\cite{Schmid2023}. It was shown that $T_c$ is governed predominantly by the nearest-neighbor hopping $t_1$ and the dimensionless correlation strength $u=U/t_1$, where $U$ is the onsite Hubbard interaction, through a scaling function $F_{\rm SC}(u)$ (Fig.~S11 in the SM~\cite{Supplementary}). The function $F_{\rm SC}(u)$ rises steeply as $u$ approaches $\sim$ 8 from below, reaches a maximum around this value, and then decreases more gradually for larger $u$. Since the values of $u$ for many cuprates lie in or near this rapidly varying regime, even relatively small material-dependent variations in $u$ can lead to substantial differences in $T_c$.
}

\revision{
Within a single-orbital Hubbard description, the leading difference between hole- and electron-doped cuprates can be represented, to a first approximation, by a particle-hole transformation accompanied by a sign change of the next-nearest-neighbor hopping $t_2$, while $t_1$ and the onsite interaction $U$ remain invariant. Since the scaling function $F_{\rm SC}(u)$ does not explicitly depend on $t_2$, it is reasonable as a first approximation to assume that the same scaling form also applies to electron-doped cuprates. Taking into account that the slope of the Uemura relation for electron-doped cuprates is approximately four times smaller than that for hole-doped cuprates~\cite{Li2019}, we obtain
\begin{equation}
T_c \simeq 0.04\, t_1 F_{\rm SC}(u),
\label{eq:tc}
\end{equation}
This relation then provides a practical way to infer the pressure evolution of the effective correlation strength $u$ from the experimentally measured $T_c$.
}

\revision{
Combining the experimental $T_c$ with the {\it ab initio} calculated $t_1$ (all computational details given in the SM~\cite{Supplementary}), we estimate $u$ by
inverting Eq.~(\ref{eq:tc}). For PCCO in the range
1--6~GPa, where the dome-shaped anomaly is absent, the inferred $u$ decreases rapidly with pressure [Fig.~\ref{fig:tc}(c)].
Extrapolating this $u$ linearly to higher pressures reproduces the complete
suppression of superconductivity at 15--20~GPa [solid line in
Fig.~\ref{fig:tc}(a)].
The same procedure applied to NCCO gives a much weaker reduction of $u$.
Thus, to be consistent with the experiment, $u$ must decrease sharply in PCCO but
slowly in NCCO under pressure.
}

\revision{
When the rare-earth 4$f$ electrons are treated as frozen core states, the calculated values of $u$ lie in the range 8.6--9.3 (Fig. S11 in the SM~\cite{Supplementary}). In contrast, the analysis based on the experimental $T_c$ in Fig.~\ref{fig:tc} requires $u$ to be smaller than $\sim$ 8, where $F_{\rm SC}(u)$ decreases rapidly with decreasing $u$. This discrepancy suggests that an additional screening channel, not captured when the 4$f$ electrons are frozen into the core, substantially reduces the effective onsite interaction $U$. Thus, the rare-earth 4$f$ electrons provide a natural candidate for such additional screening.
}

\revision{
Because of the larger atomic number of Nd, its $4f$ orbital is more contracted than that of Pr, so that, once local correlations and electron--nucleus interaction are taken into account, the Nd $4f$ level tends to lie further away from the Fermi level than the Pr $4f$ level (Fig. S12 in the SM~\cite{Supplementary}). Since the pressure dependence of $t_1$ is similar for the reference structures, the contrasting behavior of the inferred $u$ is unlikely to originate solely from the bandwidth contribution. The closer and more spatially extended Pr $4f$ states may therefore provide a screening contribution that is more sensitive to pressure-induced changes in level position or hybridization, potentially leading to a stronger and possibly nonlinear pressure dependence of $U$ in PCCO. This possibility remains qualitative because the position and pressure evolution of the localized $4f$ states are difficult to determine reliably from first principles.
}

\revision{
Finally, we return to the dome-shaped enhancement, which deviates from the curve
of Eq.~(\ref{eq:tc}) by up to $\sim 8$~K [Fig.~\ref{fig:tc}(a) and its inset].
Having excluded a structural origin above, we note that the GGA band structure
also makes a pressure-induced Lifshitz transition unlikely, since the highest
empty bands are $\simeq 2.5$~eV above the Fermi level.
Two scenarios remain plausible: an enhancement of the pairing interaction by
fluctuations associated with a nearby phase transition, as is often observed in
the vicinity of a quantum critical point~\cite{Coleman2005,Broun2008}, and a more
complex screening effect of the Pr$4f$ electrons, whose calculated $U$ is known
to depend sensitively on the $4f$ orbital occupations~\cite{Moree2018} and may
therefore respond to subtle pressure-induced changes in these occupations.
Other possibilities, including a double-dome structure arising from two distinct
superconducting order parameters, are examined and disfavored in the
SM~\cite{Supplementary}.
}

In conclusion, we have investigated the pressure dependence of superconductivity
up to 20~GPa in the electron-doped cuprates PCCO and NCCO through AC
magnetization, resistivity, and synchrotron X-ray diffraction measurements.
\revision{
    We find that $T_c$ of PCCO is rapidly suppressed and superconductivity disappears
at 17~GPa, in sharp contrast to NCCO, and that a dome-shaped enhancement of $T_c$
appears between 8 and 11~GPa.
In this pressure range, no pressure-induced structural transition is detected by our room-temperature diffraction measurements.
The contrast can be understood if the effective
correlation strength $u$ decreases much faster in PCCO than in NCCO under
pressure.
As one possible way of understanding this difference, we note that the rare-earth
$4f$ electrons 
are expected
to screen the effective interaction less strongly in the Nd compound than in the
Pr compound, following the chemical trend along the rare-earth series.
A quantitative test of this scenario
of the $4f$ orbitals, 
remains an open issue for future work.
}

\begin{acknowledgments}
We are grateful to A.~Kikkawa for experimental support.
This work was supported by the RIKEN TRIP initiative (RIKEN Quantum, Advanced
General Intelligence for Science Program, Many-body Electron Systems), JST
PRESTO Grant Number JPMJPR2597.
The synchrotron diffraction experiments were performed at the Photon Factory,
KEK.
\end{acknowledgments}

\bibliography{pcco_241011}

\providecommand{\noopsort}[1]{}\providecommand{\singleletter}[1]{#1}%
\begin{thebibliography}{39}%
\makeatletter
\providecommand \@ifxundefined [1]{%
 \@ifx{#1\undefined}
}%
\providecommand \@ifnum [1]{%
 \ifnum #1\expandafter \@firstoftwo
 \else \expandafter \@secondoftwo
 \fi
}%
\providecommand \@ifx [1]{%
 \ifx #1\expandafter \@firstoftwo
 \else \expandafter \@secondoftwo
 \fi
}%
\providecommand \natexlab [1]{#1}%
\providecommand \enquote  [1]{``#1''}%
\providecommand \bibnamefont  [1]{#1}%
\providecommand \bibfnamefont [1]{#1}%
\providecommand \citenamefont [1]{#1}%
\providecommand \href@noop [0]{\@secondoftwo}%
\providecommand \href [0]{\begingroup \@sanitize@url \@href}%
\providecommand \@href[1]{\@@startlink{#1}\@@href}%
\providecommand \@@href[1]{\endgroup#1\@@endlink}%
\providecommand \@sanitize@url [0]{\catcode `\\12\catcode `\$12\catcode `\&12\catcode `\#12\catcode `\^12\catcode `\_12\catcode `\%12\relax}%
\providecommand \@@startlink[1]{}%
\providecommand \@@endlink[0]{}%
\providecommand \url  [0]{\begingroup\@sanitize@url \@url }%
\providecommand \@url [1]{\endgroup\@href {#1}{\urlprefix }}%
\providecommand \urlprefix  [0]{URL }%
\providecommand \Eprint [0]{\href }%
\providecommand \doibase [0]{https://doi.org/}%
\providecommand \selectlanguage [0]{\@gobble}%
\providecommand \bibinfo  [0]{\@secondoftwo}%
\providecommand \bibfield  [0]{\@secondoftwo}%
\providecommand \translation [1]{[#1]}%
\providecommand \BibitemOpen [0]{}%
\providecommand \bibitemStop [0]{}%
\providecommand \bibitemNoStop [0]{.\EOS\space}%
\providecommand \EOS [0]{\spacefactor3000\relax}%
\providecommand \BibitemShut  [1]{\csname bibitem#1\endcsname}%
\let\auto@bib@innerbib\@empty
\bibitem [{\citenamefont {Ran}\ \emph {et~al.}(2019{\natexlab{a}})\citenamefont {Ran}, \citenamefont {Eckberg}, \citenamefont {Ding}, \citenamefont {Furukawa}, \citenamefont {Metz}, \citenamefont {Saha}, \citenamefont {Liu}, \citenamefont {Zic}, \citenamefont {Kim}, \citenamefont {Paglione},\ and\ \citenamefont {Butch}}]{Ran2019}%
  \BibitemOpen
  \bibfield  {author} {\bibinfo {author} {\bibfnamefont {S.}~\bibnamefont {Ran}}, \bibinfo {author} {\bibfnamefont {C.}~\bibnamefont {Eckberg}}, \bibinfo {author} {\bibfnamefont {Q.-P.}\ \bibnamefont {Ding}}, \bibinfo {author} {\bibfnamefont {Y.}~\bibnamefont {Furukawa}}, \bibinfo {author} {\bibfnamefont {T.}~\bibnamefont {Metz}}, \bibinfo {author} {\bibfnamefont {S.~R.}\ \bibnamefont {Saha}}, \bibinfo {author} {\bibfnamefont {I.-L.}\ \bibnamefont {Liu}}, \bibinfo {author} {\bibfnamefont {M.}~\bibnamefont {Zic}}, \bibinfo {author} {\bibfnamefont {H.}~\bibnamefont {Kim}}, \bibinfo {author} {\bibfnamefont {J.}~\bibnamefont {Paglione}},\ and\ \bibinfo {author} {\bibfnamefont {N.~P.}\ \bibnamefont {Butch}},\ }\bibfield  {title} {\bibinfo {title} {Nearly ferromagnetic spin-triplet superconductivity},\ }\href {https://doi.org/10.1126/science.aav8645} {\bibfield  {journal} {\bibinfo  {journal} {Science}\ }\textbf {\bibinfo {volume} {365}},\ \bibinfo {pages} {684} (\bibinfo {year} {2019}{\natexlab{a}})}\BibitemShut {NoStop}%
\bibitem [{\citenamefont {Ran}\ \emph {et~al.}(2019{\natexlab{b}})\citenamefont {Ran}, \citenamefont {Liu}, \citenamefont {Eo}, \citenamefont {Campbell}, \citenamefont {Neves}, \citenamefont {Fuhrman}, \citenamefont {Saha}, \citenamefont {Eckberg}, \citenamefont {Kim}, \citenamefont {Graf}, \citenamefont {Balakirev}, \citenamefont {Singleton}, \citenamefont {Paglione},\ and\ \citenamefont {Butch}}]{Ran2019b}%
  \BibitemOpen
  \bibfield  {author} {\bibinfo {author} {\bibfnamefont {S.}~\bibnamefont {Ran}}, \bibinfo {author} {\bibfnamefont {I.-L.}\ \bibnamefont {Liu}}, \bibinfo {author} {\bibfnamefont {Y.~S.}\ \bibnamefont {Eo}}, \bibinfo {author} {\bibfnamefont {D.~J.}\ \bibnamefont {Campbell}}, \bibinfo {author} {\bibfnamefont {P.~M.}\ \bibnamefont {Neves}}, \bibinfo {author} {\bibfnamefont {W.~T.}\ \bibnamefont {Fuhrman}}, \bibinfo {author} {\bibfnamefont {S.~R.}\ \bibnamefont {Saha}}, \bibinfo {author} {\bibfnamefont {C.}~\bibnamefont {Eckberg}}, \bibinfo {author} {\bibfnamefont {H.}~\bibnamefont {Kim}}, \bibinfo {author} {\bibfnamefont {D.}~\bibnamefont {Graf}}, \bibinfo {author} {\bibfnamefont {F.}~\bibnamefont {Balakirev}}, \bibinfo {author} {\bibfnamefont {J.}~\bibnamefont {Singleton}}, \bibinfo {author} {\bibfnamefont {J.}~\bibnamefont {Paglione}},\ and\ \bibinfo {author} {\bibfnamefont {N.~P.}\ \bibnamefont {Butch}},\ }\bibfield  {title} {\bibinfo {title} {{Extreme Magnetic Field-Boosted Superconductivity}},\ }\href {https://doi.org/10.1038/s41567-019-0670-x} {\bibfield  {journal} {\bibinfo  {journal} {Nature Physics}\ }\textbf {\bibinfo {volume} {15}},\ \bibinfo {pages} {1250} (\bibinfo {year} {2019}{\natexlab{b}})}\BibitemShut {NoStop}%
\bibitem [{\citenamefont {Sheikin}\ \emph {et~al.}(2001)\citenamefont {Sheikin}, \citenamefont {Huxley}, \citenamefont {Braithwaite}, \citenamefont {Brison}, \citenamefont {Watanabe}, \citenamefont {Miyake},\ and\ \citenamefont {Flouquet}}]{Sheikin2001}%
  \BibitemOpen
  \bibfield  {author} {\bibinfo {author} {\bibfnamefont {I.}~\bibnamefont {Sheikin}}, \bibinfo {author} {\bibfnamefont {A.}~\bibnamefont {Huxley}}, \bibinfo {author} {\bibfnamefont {D.}~\bibnamefont {Braithwaite}}, \bibinfo {author} {\bibfnamefont {J.~P.}\ \bibnamefont {Brison}}, \bibinfo {author} {\bibfnamefont {S.}~\bibnamefont {Watanabe}}, \bibinfo {author} {\bibfnamefont {K.}~\bibnamefont {Miyake}},\ and\ \bibinfo {author} {\bibfnamefont {J.}~\bibnamefont {Flouquet}},\ }\bibfield  {title} {\bibinfo {title} {Anisotropy and pressure dependence of the upper critical field of the ferromagnetic superconductor {${\mathrm{UGe}}_{2}$}},\ }\href {https://doi.org/10.1103/PhysRevB.64.220503} {\bibfield  {journal} {\bibinfo  {journal} {Phys. Rev. B}\ }\textbf {\bibinfo {volume} {64}},\ \bibinfo {pages} {220503} (\bibinfo {year} {2001})}\BibitemShut {NoStop}%
\bibitem [{\citenamefont {Lévy}\ \emph {et~al.}(2005)\citenamefont {Lévy}, \citenamefont {Sheikin}, \citenamefont {Grenier},\ and\ \citenamefont {Huxley}}]{Levy2005}%
  \BibitemOpen
  \bibfield  {author} {\bibinfo {author} {\bibfnamefont {F.}~\bibnamefont {Lévy}}, \bibinfo {author} {\bibfnamefont {I.}~\bibnamefont {Sheikin}}, \bibinfo {author} {\bibfnamefont {B.}~\bibnamefont {Grenier}},\ and\ \bibinfo {author} {\bibfnamefont {A.~D.}\ \bibnamefont {Huxley}},\ }\bibfield  {title} {\bibinfo {title} {{Magnetic Field-Induced Superconductivity in the Ferromagnet URhGe}},\ }\href {https://doi.org/10.1126/science.1115498} {\bibfield  {journal} {\bibinfo  {journal} {Science}\ }\textbf {\bibinfo {volume} {309}},\ \bibinfo {pages} {1343} (\bibinfo {year} {2005})}\BibitemShut {NoStop}%
\bibitem [{\citenamefont {Aoki}\ \emph {et~al.}(2009)\citenamefont {Aoki}, \citenamefont {D.~Matsuda}, \citenamefont {Taufour}, \citenamefont {Hassinger}, \citenamefont {Knebel},\ and\ \citenamefont {Flouquet}}]{Aoki2009}%
  \BibitemOpen
  \bibfield  {author} {\bibinfo {author} {\bibfnamefont {D.}~\bibnamefont {Aoki}}, \bibinfo {author} {\bibfnamefont {T.}~\bibnamefont {D.~Matsuda}}, \bibinfo {author} {\bibfnamefont {V.}~\bibnamefont {Taufour}}, \bibinfo {author} {\bibfnamefont {E.}~\bibnamefont {Hassinger}}, \bibinfo {author} {\bibfnamefont {G.}~\bibnamefont {Knebel}},\ and\ \bibinfo {author} {\bibfnamefont {J.}~\bibnamefont {Flouquet}},\ }\bibfield  {title} {\bibinfo {title} {{Extremely Large and Anisotropic Upper Critical Field and the Ferromagnetic Instability in UCoGe}},\ }\href {https://doi.org/10.1143/JPSJ.78.113709} {\bibfield  {journal} {\bibinfo  {journal} {Journal of the Physical Society of Japan}\ }\textbf {\bibinfo {volume} {78}},\ \bibinfo {pages} {113709} (\bibinfo {year} {2009})}\BibitemShut {NoStop}%
\bibitem [{\citenamefont {Hasselbach}\ \emph {et~al.}(1989)\citenamefont {Hasselbach}, \citenamefont {Taillefer},\ and\ \citenamefont {Flouquet}}]{Hasselbach1989}%
  \BibitemOpen
  \bibfield  {author} {\bibinfo {author} {\bibfnamefont {K.}~\bibnamefont {Hasselbach}}, \bibinfo {author} {\bibfnamefont {L.}~\bibnamefont {Taillefer}},\ and\ \bibinfo {author} {\bibfnamefont {J.}~\bibnamefont {Flouquet}},\ }\bibfield  {title} {\bibinfo {title} {{Critical point in the superconducting phase diagram of ${\mathrm{UPt}}_{3}$}},\ }\href {https://doi.org/10.1103/PhysRevLett.63.93} {\bibfield  {journal} {\bibinfo  {journal} {Phys. Rev. Lett.}\ }\textbf {\bibinfo {volume} {63}},\ \bibinfo {pages} {93} (\bibinfo {year} {1989})}\BibitemShut {NoStop}%
\bibitem [{\citenamefont {Radovan}\ \emph {et~al.}(2003)\citenamefont {Radovan}, \citenamefont {Fortune}, \citenamefont {Murphy}, \citenamefont {Hannahs}, \citenamefont {Palm}, \citenamefont {Tozer},\ and\ \citenamefont {Hall}}]{Radovan2003}%
  \BibitemOpen
  \bibfield  {author} {\bibinfo {author} {\bibfnamefont {H.~A.}\ \bibnamefont {Radovan}}, \bibinfo {author} {\bibfnamefont {N.~A.}\ \bibnamefont {Fortune}}, \bibinfo {author} {\bibfnamefont {T.~P.}\ \bibnamefont {Murphy}}, \bibinfo {author} {\bibfnamefont {S.~T.}\ \bibnamefont {Hannahs}}, \bibinfo {author} {\bibfnamefont {E.~C.}\ \bibnamefont {Palm}}, \bibinfo {author} {\bibfnamefont {S.~W.}\ \bibnamefont {Tozer}},\ and\ \bibinfo {author} {\bibfnamefont {D.}~\bibnamefont {Hall}},\ }\bibfield  {title} {\bibinfo {title} {Magnetic enhancement of superconductivity from electron spin domains},\ }\href {https://doi.org/10.1038/nature01842} {\bibfield  {journal} {\bibinfo  {journal} {Nature}\ }\textbf {\bibinfo {volume} {425}},\ \bibinfo {pages} {51} (\bibinfo {year} {2003})}\BibitemShut {NoStop}%
\bibitem [{\citenamefont {Bianchi}\ \emph {et~al.}(2003)\citenamefont {Bianchi}, \citenamefont {Movshovich}, \citenamefont {Capan}, \citenamefont {Pagliuso},\ and\ \citenamefont {Sarrao}}]{Bianchi2003}%
  \BibitemOpen
  \bibfield  {author} {\bibinfo {author} {\bibfnamefont {A.}~\bibnamefont {Bianchi}}, \bibinfo {author} {\bibfnamefont {R.}~\bibnamefont {Movshovich}}, \bibinfo {author} {\bibfnamefont {C.}~\bibnamefont {Capan}}, \bibinfo {author} {\bibfnamefont {P.~G.}\ \bibnamefont {Pagliuso}},\ and\ \bibinfo {author} {\bibfnamefont {J.~L.}\ \bibnamefont {Sarrao}},\ }\bibfield  {title} {\bibinfo {title} {{Possible Fulde-Ferrell-Larkin-Ovchinnikov Superconducting State in ${\mathrm{C}\mathrm{e}\mathrm{C}\mathrm{o}\mathrm{I}\mathrm{n}}_{5}$}},\ }\href {https://doi.org/10.1103/PhysRevLett.91.187004} {\bibfield  {journal} {\bibinfo  {journal} {Phys. Rev. Lett.}\ }\textbf {\bibinfo {volume} {91}},\ \bibinfo {pages} {187004} (\bibinfo {year} {2003})}\BibitemShut {NoStop}%
\bibitem [{\citenamefont {Singleton}\ \emph {et~al.}(2000)\citenamefont {Singleton}, \citenamefont {Symington}, \citenamefont {Nam}, \citenamefont {Ardavan}, \citenamefont {Kurmoo},\ and\ \citenamefont {Day}}]{Singleton2000}%
  \BibitemOpen
  \bibfield  {author} {\bibinfo {author} {\bibfnamefont {J.}~\bibnamefont {Singleton}}, \bibinfo {author} {\bibfnamefont {J.~A.}\ \bibnamefont {Symington}}, \bibinfo {author} {\bibfnamefont {M.-S.}\ \bibnamefont {Nam}}, \bibinfo {author} {\bibfnamefont {A.}~\bibnamefont {Ardavan}}, \bibinfo {author} {\bibfnamefont {M.}~\bibnamefont {Kurmoo}},\ and\ \bibinfo {author} {\bibfnamefont {P.}~\bibnamefont {Day}},\ }\bibfield  {title} {\bibinfo {title} {{Observation of the Fulde-Ferrell-Larkin-Ovchinnikov state in the quasi-two-dimensional organic superconductor $\kappa$-(BEDT-TTF)$_2$Cu(NCS)$ _2$ (BEDT-TTF=bis(ethylene-dithio)tetrathiafulvalene)}},\ }\href {https://doi.org/10.1088/0953-8984/12/40/102} {\bibfield  {journal} {\bibinfo  {journal} {Journal of Physics: Condensed Matter}\ }\textbf {\bibinfo {volume} {12}},\ \bibinfo {pages} {L641} (\bibinfo {year} {2000})}\BibitemShut {NoStop}%
\bibitem [{\citenamefont {Balicas}\ \emph {et~al.}(2001)\citenamefont {Balicas}, \citenamefont {Brooks}, \citenamefont {Storr}, \citenamefont {Uji}, \citenamefont {Tokumoto}, \citenamefont {Tanaka}, \citenamefont {Kobayashi}, \citenamefont {Kobayashi}, \citenamefont {Barzykin},\ and\ \citenamefont {Gor'kov}}]{Balicas2001}%
  \BibitemOpen
  \bibfield  {author} {\bibinfo {author} {\bibfnamefont {L.}~\bibnamefont {Balicas}}, \bibinfo {author} {\bibfnamefont {J.~S.}\ \bibnamefont {Brooks}}, \bibinfo {author} {\bibfnamefont {K.}~\bibnamefont {Storr}}, \bibinfo {author} {\bibfnamefont {S.}~\bibnamefont {Uji}}, \bibinfo {author} {\bibfnamefont {M.}~\bibnamefont {Tokumoto}}, \bibinfo {author} {\bibfnamefont {H.}~\bibnamefont {Tanaka}}, \bibinfo {author} {\bibfnamefont {H.}~\bibnamefont {Kobayashi}}, \bibinfo {author} {\bibfnamefont {A.}~\bibnamefont {Kobayashi}}, \bibinfo {author} {\bibfnamefont {V.}~\bibnamefont {Barzykin}},\ and\ \bibinfo {author} {\bibfnamefont {L.~P.}\ \bibnamefont {Gor'kov}},\ }\bibfield  {title} {\bibinfo {title} {Superconductivity in an organic insulator at very high magnetic fields},\ }\href {https://doi.org/10.1103/PhysRevLett.87.067002} {\bibfield  {journal} {\bibinfo  {journal} {Phys. Rev. Lett.}\ }\textbf {\bibinfo {volume} {87}},\ \bibinfo {pages} {067002} (\bibinfo {year} {2001})}\BibitemShut {NoStop}%
\bibitem [{\citenamefont {Kasahara}\ \emph {et~al.}(2020)\citenamefont {Kasahara}, \citenamefont {Sato}, \citenamefont {Licciardello}, \citenamefont {\ifmmode~\check{C}\else \v{C}\fi{}ulo}, \citenamefont {Arsenijevi\ifmmode~\acute{c}\else \'{c}\fi{}}, \citenamefont {Ottenbros}, \citenamefont {Tominaga}, \citenamefont {B\"oker}, \citenamefont {Eremin}, \citenamefont {Shibauchi}, \citenamefont {Wosnitza}, \citenamefont {Hussey},\ and\ \citenamefont {Matsuda}}]{Kasahara2020}%
  \BibitemOpen
  \bibfield  {author} {\bibinfo {author} {\bibfnamefont {S.}~\bibnamefont {Kasahara}}, \bibinfo {author} {\bibfnamefont {Y.}~\bibnamefont {Sato}}, \bibinfo {author} {\bibfnamefont {S.}~\bibnamefont {Licciardello}}, \bibinfo {author} {\bibfnamefont {M.}~\bibnamefont {\ifmmode~\check{C}\else \v{C}\fi{}ulo}}, \bibinfo {author} {\bibfnamefont {S.}~\bibnamefont {Arsenijevi\ifmmode~\acute{c}\else \'{c}\fi{}}}, \bibinfo {author} {\bibfnamefont {T.}~\bibnamefont {Ottenbros}}, \bibinfo {author} {\bibfnamefont {T.}~\bibnamefont {Tominaga}}, \bibinfo {author} {\bibfnamefont {J.}~\bibnamefont {B\"oker}}, \bibinfo {author} {\bibfnamefont {I.}~\bibnamefont {Eremin}}, \bibinfo {author} {\bibfnamefont {T.}~\bibnamefont {Shibauchi}}, \bibinfo {author} {\bibfnamefont {J.}~\bibnamefont {Wosnitza}}, \bibinfo {author} {\bibfnamefont {N.~E.}\ \bibnamefont {Hussey}},\ and\ \bibinfo {author} {\bibfnamefont {Y.}~\bibnamefont {Matsuda}},\ }\bibfield  {title} {\bibinfo {title} {{Evidence for an Fulde-Ferrell-Larkin-Ovchinnikov State with Segmented Vortices in the BCS-BEC-Crossover Superconductor FeSe}},\ }\href {https://doi.org/10.1103/PhysRevLett.124.107001} {\bibfield  {journal} {\bibinfo  {journal} {Phys. Rev. Lett.}\ }\textbf {\bibinfo {volume} {124}},\ \bibinfo {pages} {107001} (\bibinfo {year} {2020})}\BibitemShut {NoStop}%
\bibitem [{\citenamefont {Chang}\ \emph {et~al.}(2012)\citenamefont {Chang}, \citenamefont {Blackburn}, \citenamefont {Holmes}, \citenamefont {Christensen}, \citenamefont {Larsen}, \citenamefont {Mesot}, \citenamefont {Liang}, \citenamefont {Bonn}, \citenamefont {Hardy}, \citenamefont {Watenphul}, \citenamefont {v.~Zimmermann}, \citenamefont {Forgan},\ and\ \citenamefont {Hayden}}]{Chang2012}%
  \BibitemOpen
  \bibfield  {author} {\bibinfo {author} {\bibfnamefont {J.}~\bibnamefont {Chang}}, \bibinfo {author} {\bibfnamefont {E.}~\bibnamefont {Blackburn}}, \bibinfo {author} {\bibfnamefont {A.~T.}\ \bibnamefont {Holmes}}, \bibinfo {author} {\bibfnamefont {N.~B.}\ \bibnamefont {Christensen}}, \bibinfo {author} {\bibfnamefont {J.}~\bibnamefont {Larsen}}, \bibinfo {author} {\bibfnamefont {J.}~\bibnamefont {Mesot}}, \bibinfo {author} {\bibfnamefont {R.}~\bibnamefont {Liang}}, \bibinfo {author} {\bibfnamefont {D.~A.}\ \bibnamefont {Bonn}}, \bibinfo {author} {\bibfnamefont {W.~N.}\ \bibnamefont {Hardy}}, \bibinfo {author} {\bibfnamefont {A.}~\bibnamefont {Watenphul}}, \bibinfo {author} {\bibfnamefont {M.}~\bibnamefont {v.~Zimmermann}}, \bibinfo {author} {\bibfnamefont {E.~M.}\ \bibnamefont {Forgan}},\ and\ \bibinfo {author} {\bibfnamefont {S.~M.}\ \bibnamefont {Hayden}},\ }\bibfield  {title} {\bibinfo {title} {Direct observation of competition between superconductivity and charge density wave order in {YBa$_2$Cu$_3$O$_{6.67}$}},\ }\href {https://doi.org/10.1038/nphys2456} {\bibfield  {journal} {\bibinfo  {journal} {Nature Physics}\ }\textbf {\bibinfo {volume} {8}},\ \bibinfo {pages} {871} (\bibinfo {year} {2012})}\BibitemShut {NoStop}%
\bibitem [{\citenamefont {Cao}\ \emph {et~al.}(2018)\citenamefont {Cao}, \citenamefont {Fatemi}, \citenamefont {Fang}, \citenamefont {Watanabe}, \citenamefont {Taniguchi}, \citenamefont {Kaxiras},\ and\ \citenamefont {{Jarillo-Herrero}}}]{Cao2018}%
  \BibitemOpen
  \bibfield  {author} {\bibinfo {author} {\bibfnamefont {Y.}~\bibnamefont {Cao}}, \bibinfo {author} {\bibfnamefont {V.}~\bibnamefont {Fatemi}}, \bibinfo {author} {\bibfnamefont {S.}~\bibnamefont {Fang}}, \bibinfo {author} {\bibfnamefont {K.}~\bibnamefont {Watanabe}}, \bibinfo {author} {\bibfnamefont {T.}~\bibnamefont {Taniguchi}}, \bibinfo {author} {\bibfnamefont {E.}~\bibnamefont {Kaxiras}},\ and\ \bibinfo {author} {\bibfnamefont {P.}~\bibnamefont {{Jarillo-Herrero}}},\ }\bibfield  {title} {\bibinfo {title} {{Unconventional Superconductivity in Magic-Angle Graphene Superlattices}},\ }\href {https://doi.org/10.1038/nature26160} {\bibfield  {journal} {\bibinfo  {journal} {Nature}\ }\textbf {\bibinfo {volume} {556}},\ \bibinfo {pages} {43} (\bibinfo {year} {2018})}\BibitemShut {NoStop}%
\bibitem [{\citenamefont {Zhou}\ \emph {et~al.}(2025)\citenamefont {Zhou}, \citenamefont {Jiang}, \citenamefont {Karnatak}, \citenamefont {Wang}, \citenamefont {Wagner}, \citenamefont {Watanabe}, \citenamefont {Taniguchi}, \citenamefont {Schönenberger}, \citenamefont {Parameswaran}, \citenamefont {Simon},\ and\ \citenamefont {Banerjee}}]{Zhou2025}%
  \BibitemOpen
  \bibfield  {author} {\bibinfo {author} {\bibfnamefont {Z.}~\bibnamefont {Zhou}}, \bibinfo {author} {\bibfnamefont {J.}~\bibnamefont {Jiang}}, \bibinfo {author} {\bibfnamefont {P.}~\bibnamefont {Karnatak}}, \bibinfo {author} {\bibfnamefont {Z.}~\bibnamefont {Wang}}, \bibinfo {author} {\bibfnamefont {G.}~\bibnamefont {Wagner}}, \bibinfo {author} {\bibfnamefont {K.}~\bibnamefont {Watanabe}}, \bibinfo {author} {\bibfnamefont {T.}~\bibnamefont {Taniguchi}}, \bibinfo {author} {\bibfnamefont {C.}~\bibnamefont {Schönenberger}}, \bibinfo {author} {\bibfnamefont {S.~A.}\ \bibnamefont {Parameswaran}}, \bibinfo {author} {\bibfnamefont {S.~H.}\ \bibnamefont {Simon}},\ and\ \bibinfo {author} {\bibfnamefont {M.}~\bibnamefont {Banerjee}},\ }\bibfield  {title} {\bibinfo {title} {{Gate-Tunable Double-Dome Superconductivity in Twisted Trilayer Graphene}},\ }\href {https://doi.org/10.1038/s41567-025-03040-2} {\bibfield  {journal} {\bibinfo  {journal} {Nature Physics}\ }\textbf {\bibinfo {volume} {21}},\ \bibinfo {pages} {1773} (\bibinfo {year} {2025})}\BibitemShut {NoStop}%
\bibitem [{\citenamefont {Iimura}\ \emph {et~al.}(2012)\citenamefont {Iimura}, \citenamefont {Matsuishi}, \citenamefont {Sato}, \citenamefont {Hanna}, \citenamefont {Muraba}, \citenamefont {Kim}, \citenamefont {Kim}, \citenamefont {Takata},\ and\ \citenamefont {Hosono}}]{Iimura2012}%
  \BibitemOpen
  \bibfield  {author} {\bibinfo {author} {\bibfnamefont {S.}~\bibnamefont {Iimura}}, \bibinfo {author} {\bibfnamefont {S.}~\bibnamefont {Matsuishi}}, \bibinfo {author} {\bibfnamefont {H.}~\bibnamefont {Sato}}, \bibinfo {author} {\bibfnamefont {T.}~\bibnamefont {Hanna}}, \bibinfo {author} {\bibfnamefont {Y.}~\bibnamefont {Muraba}}, \bibinfo {author} {\bibfnamefont {S.~W.}\ \bibnamefont {Kim}}, \bibinfo {author} {\bibfnamefont {J.~E.}\ \bibnamefont {Kim}}, \bibinfo {author} {\bibfnamefont {M.}~\bibnamefont {Takata}},\ and\ \bibinfo {author} {\bibfnamefont {H.}~\bibnamefont {Hosono}},\ }\bibfield  {title} {\bibinfo {title} {{Two-Dome Structure in Electron-Doped Iron Arsenide Superconductors}},\ }\href {https://doi.org/10.1038/ncomms1913} {\bibfield  {journal} {\bibinfo  {journal} {Nature Communications}\ }\textbf {\bibinfo {volume} {3}},\ \bibinfo {pages} {943} (\bibinfo {year} {2012})}\BibitemShut {NoStop}%
\bibitem [{\citenamefont {Hiraishi}\ \emph {et~al.}(2014)\citenamefont {Hiraishi}, \citenamefont {Iimura}, \citenamefont {Kojima}, \citenamefont {Yamaura}, \citenamefont {Hiraka}, \citenamefont {Ikeda}, \citenamefont {Miao}, \citenamefont {Ishikawa}, \citenamefont {Torii}, \citenamefont {Miyazaki}, \citenamefont {Yamauchi}, \citenamefont {Koda}, \citenamefont {Ishii}, \citenamefont {Yoshida}, \citenamefont {Mizuki}, \citenamefont {Kadono}, \citenamefont {Kumai}, \citenamefont {Kamiyama}, \citenamefont {Otomo}, \citenamefont {Murakami}, \citenamefont {Matsuishi},\ and\ \citenamefont {Hosono}}]{Hiraishi2014}%
  \BibitemOpen
  \bibfield  {author} {\bibinfo {author} {\bibfnamefont {M.}~\bibnamefont {Hiraishi}}, \bibinfo {author} {\bibfnamefont {S.}~\bibnamefont {Iimura}}, \bibinfo {author} {\bibfnamefont {K.~M.}\ \bibnamefont {Kojima}}, \bibinfo {author} {\bibfnamefont {J.}~\bibnamefont {Yamaura}}, \bibinfo {author} {\bibfnamefont {H.}~\bibnamefont {Hiraka}}, \bibinfo {author} {\bibfnamefont {K.}~\bibnamefont {Ikeda}}, \bibinfo {author} {\bibfnamefont {P.}~\bibnamefont {Miao}}, \bibinfo {author} {\bibfnamefont {Y.}~\bibnamefont {Ishikawa}}, \bibinfo {author} {\bibfnamefont {S.}~\bibnamefont {Torii}}, \bibinfo {author} {\bibfnamefont {M.}~\bibnamefont {Miyazaki}}, \bibinfo {author} {\bibfnamefont {I.}~\bibnamefont {Yamauchi}}, \bibinfo {author} {\bibfnamefont {A.}~\bibnamefont {Koda}}, \bibinfo {author} {\bibfnamefont {K.}~\bibnamefont {Ishii}}, \bibinfo {author} {\bibfnamefont {M.}~\bibnamefont {Yoshida}}, \bibinfo {author} {\bibfnamefont {J.}~\bibnamefont {Mizuki}}, \bibinfo {author} {\bibfnamefont {R.}~\bibnamefont {Kadono}}, \bibinfo {author} {\bibfnamefont {R.}~\bibnamefont {Kumai}}, \bibinfo {author} {\bibfnamefont {T.}~\bibnamefont {Kamiyama}}, \bibinfo {author} {\bibfnamefont {T.}~\bibnamefont {Otomo}}, \bibinfo {author} {\bibfnamefont {Y.}~\bibnamefont {Murakami}}, \bibinfo {author} {\bibfnamefont {S.}~\bibnamefont {Matsuishi}},\ and\ \bibinfo {author} {\bibfnamefont {H.}~\bibnamefont {Hosono}},\ }\bibfield  {title} {\bibinfo {title} {Bipartite magnetic parent phases in the iron oxypnictide superconductor},\ }\href {https://doi.org/10.1038/nphys2906} {\bibfield  {journal} {\bibinfo  {journal} {Nature Physics}\ }\textbf {\bibinfo {volume} {10}},\ \bibinfo {pages} {300} (\bibinfo {year} {2014})}\BibitemShut {NoStop}%
\bibitem [{\citenamefont {Yuan}\ \emph {et~al.}(2003)\citenamefont {Yuan}, \citenamefont {Grosche}, \citenamefont {Deppe}, \citenamefont {Geibel}, \citenamefont {Sparn},\ and\ \citenamefont {Steglich}}]{Yuan2003}%
  \BibitemOpen
  \bibfield  {author} {\bibinfo {author} {\bibfnamefont {H.~Q.}\ \bibnamefont {Yuan}}, \bibinfo {author} {\bibfnamefont {F.~M.}\ \bibnamefont {Grosche}}, \bibinfo {author} {\bibfnamefont {M.}~\bibnamefont {Deppe}}, \bibinfo {author} {\bibfnamefont {C.}~\bibnamefont {Geibel}}, \bibinfo {author} {\bibfnamefont {G.}~\bibnamefont {Sparn}},\ and\ \bibinfo {author} {\bibfnamefont {F.}~\bibnamefont {Steglich}},\ }\bibfield  {title} {\bibinfo {title} {{Observation of Two Distinct Superconducting Phases in CeCu$_2$Si$_2$}},\ }\href {https://doi.org/10.1126/science.1091648} {\bibfield  {journal} {\bibinfo  {journal} {Science}\ }\textbf {\bibinfo {volume} {302}},\ \bibinfo {pages} {2104} (\bibinfo {year} {2003})}\BibitemShut {NoStop}%
\bibitem [{\citenamefont {Sun}\ \emph {et~al.}(2016)\citenamefont {Sun}, \citenamefont {Matsuura}, \citenamefont {Ye}, \citenamefont {Mizukami}, \citenamefont {Shimozawa}, \citenamefont {Matsubayashi}, \citenamefont {Yamashita}, \citenamefont {Watashige}, \citenamefont {Kasahara}, \citenamefont {Matsuda}, \citenamefont {Yan}, \citenamefont {Sales}, \citenamefont {Uwatoko}, \citenamefont {Cheng},\ and\ \citenamefont {Shibauchi}}]{Sun2016}%
  \BibitemOpen
  \bibfield  {author} {\bibinfo {author} {\bibfnamefont {J.~P.}\ \bibnamefont {Sun}}, \bibinfo {author} {\bibfnamefont {K.}~\bibnamefont {Matsuura}}, \bibinfo {author} {\bibfnamefont {G.~Z.}\ \bibnamefont {Ye}}, \bibinfo {author} {\bibfnamefont {Y.}~\bibnamefont {Mizukami}}, \bibinfo {author} {\bibfnamefont {M.}~\bibnamefont {Shimozawa}}, \bibinfo {author} {\bibfnamefont {K.}~\bibnamefont {Matsubayashi}}, \bibinfo {author} {\bibfnamefont {M.}~\bibnamefont {Yamashita}}, \bibinfo {author} {\bibfnamefont {T.}~\bibnamefont {Watashige}}, \bibinfo {author} {\bibfnamefont {S.}~\bibnamefont {Kasahara}}, \bibinfo {author} {\bibfnamefont {Y.}~\bibnamefont {Matsuda}}, \bibinfo {author} {\bibfnamefont {J.~Q.}\ \bibnamefont {Yan}}, \bibinfo {author} {\bibfnamefont {B.~C.}\ \bibnamefont {Sales}}, \bibinfo {author} {\bibfnamefont {Y.}~\bibnamefont {Uwatoko}}, \bibinfo {author} {\bibfnamefont {J.~G.}\ \bibnamefont {Cheng}},\ and\ \bibinfo {author} {\bibfnamefont {T.}~\bibnamefont {Shibauchi}},\ }\bibfield  {title} {\bibinfo {title} {{Dome-Shaped Magnetic Order Competing with High-Temperature Superconductivity at High Pressures in {{FeSe}}}},\ }\href {https://doi.org/10.1038/ncomms12146} {\bibfield  {journal} {\bibinfo  {journal} {Nature Communications}\ }\textbf {\bibinfo {volume} {7}},\ \bibinfo {pages} {12146} (\bibinfo {year} {2016})}\BibitemShut {NoStop}%
\bibitem [{\citenamefont {Deng}\ \emph {et~al.}(2019)\citenamefont {Deng}, \citenamefont {Zheng}, \citenamefont {Wu}, \citenamefont {Huyan}, \citenamefont {Wu}, \citenamefont {Nie}, \citenamefont {Cho},\ and\ \citenamefont {Chu}}]{Deng2019}%
  \BibitemOpen
  \bibfield  {author} {\bibinfo {author} {\bibfnamefont {L.}~\bibnamefont {Deng}}, \bibinfo {author} {\bibfnamefont {Y.}~\bibnamefont {Zheng}}, \bibinfo {author} {\bibfnamefont {Z.}~\bibnamefont {Wu}}, \bibinfo {author} {\bibfnamefont {S.}~\bibnamefont {Huyan}}, \bibinfo {author} {\bibfnamefont {H.-C.}\ \bibnamefont {Wu}}, \bibinfo {author} {\bibfnamefont {Y.}~\bibnamefont {Nie}}, \bibinfo {author} {\bibfnamefont {K.}~\bibnamefont {Cho}},\ and\ \bibinfo {author} {\bibfnamefont {C.-W.}\ \bibnamefont {Chu}},\ }\bibfield  {title} {\bibinfo {title} {Higher superconducting transition temperature by breaking the universal pressure relation},\ }\href {https://doi.org/10.1073/pnas.1819512116} {\bibfield  {journal} {\bibinfo  {journal} {Proceedings of the National Academy of Sciences}\ }\textbf {\bibinfo {volume} {116}},\ \bibinfo {pages} {2004} (\bibinfo {year} {2019})}\BibitemShut {NoStop}%
\bibitem [{\citenamefont {Mor\'ee}\ \emph {et~al.}(2024)\citenamefont {Mor\'ee}, \citenamefont {Yamaji},\ and\ \citenamefont {Imada}}]{Moree2024}%
  \BibitemOpen
  \bibfield  {author} {\bibinfo {author} {\bibfnamefont {J.-B.}\ \bibnamefont {Mor\'ee}}, \bibinfo {author} {\bibfnamefont {Y.}~\bibnamefont {Yamaji}},\ and\ \bibinfo {author} {\bibfnamefont {M.}~\bibnamefont {Imada}},\ }\bibfield  {title} {\bibinfo {title} {{Dome structure in pressure dependence of superconducting transition temperature for ${\mathrm{HgBa}}_{2}{\mathrm{Ca}}_{2}{\mathrm{Cu}}_{3}{\mathrm{O}}_{8}$: Studies by ab initio low-energy effective Hamiltonian}},\ }\href {https://doi.org/10.1103/PhysRevResearch.6.023163} {\bibfield  {journal} {\bibinfo  {journal} {Phys. Rev. Res.}\ }\textbf {\bibinfo {volume} {6}},\ \bibinfo {pages} {023163} (\bibinfo {year} {2024})}\BibitemShut {NoStop}%
\bibitem [{\citenamefont {Takeshita}\ \emph {et~al.}(2013)\citenamefont {Takeshita}, \citenamefont {Yamamoto}, \citenamefont {Iyo},\ and\ \citenamefont {Eisaki}}]{Takeshita2013}%
  \BibitemOpen
  \bibfield  {author} {\bibinfo {author} {\bibfnamefont {N.}~\bibnamefont {Takeshita}}, \bibinfo {author} {\bibfnamefont {A.}~\bibnamefont {Yamamoto}}, \bibinfo {author} {\bibfnamefont {A.}~\bibnamefont {Iyo}},\ and\ \bibinfo {author} {\bibfnamefont {H.}~\bibnamefont {Eisaki}},\ }\bibfield  {title} {\bibinfo {title} {{Zero Resistivity above 150 K in HgBa$_2$Ca$_2$Cu$_3$O$_{8+\delta}$ at High Pressure}},\ }\href {https://doi.org/10.7566/JPSJ.82.023711} {\bibfield  {journal} {\bibinfo  {journal} {Journal of the Physical Society of Japan}\ }\textbf {\bibinfo {volume} {82}},\ \bibinfo {pages} {023711} (\bibinfo {year} {2013})}\BibitemShut {NoStop}%
\bibitem [{\citenamefont {Yamamoto}\ \emph {et~al.}(2015)\citenamefont {Yamamoto}, \citenamefont {Takeshita}, \citenamefont {Terakura},\ and\ \citenamefont {Tokura}}]{Yamamoto2015}%
  \BibitemOpen
  \bibfield  {author} {\bibinfo {author} {\bibfnamefont {A.}~\bibnamefont {Yamamoto}}, \bibinfo {author} {\bibfnamefont {N.}~\bibnamefont {Takeshita}}, \bibinfo {author} {\bibfnamefont {C.}~\bibnamefont {Terakura}},\ and\ \bibinfo {author} {\bibfnamefont {Y.}~\bibnamefont {Tokura}},\ }\bibfield  {title} {\bibinfo {title} {{High Pressure Effects Revisited for the Cuprate Superconductor Family with Highest Critical Temperature}},\ }\href {https://doi.org/10.1038/ncomms9990} {\bibfield  {journal} {\bibinfo  {journal} {Nature Communications}\ }\textbf {\bibinfo {volume} {6}},\ \bibinfo {pages} {8990} (\bibinfo {year} {2015})}\BibitemShut {NoStop}%
\bibitem [{\citenamefont {Mor\'ee}\ \emph {et~al.}(2022)\citenamefont {Mor\'ee}, \citenamefont {Hirayama}, \citenamefont {Schmid}, \citenamefont {Yamaji},\ and\ \citenamefont {Imada}}]{Moree2022}%
  \BibitemOpen
  \bibfield  {author} {\bibinfo {author} {\bibfnamefont {J.-B.}\ \bibnamefont {Mor\'ee}}, \bibinfo {author} {\bibfnamefont {M.}~\bibnamefont {Hirayama}}, \bibinfo {author} {\bibfnamefont {M.~T.}\ \bibnamefont {Schmid}}, \bibinfo {author} {\bibfnamefont {Y.}~\bibnamefont {Yamaji}},\ and\ \bibinfo {author} {\bibfnamefont {M.}~\bibnamefont {Imada}},\ }\bibfield  {title} {\bibinfo {title} {{\textit{Ab initio} low-energy effective {H}amiltonians for the high-temperature superconducting cuprates {${\mathrm{Bi}}_{2}{\mathrm{Sr}}_{2}{\mathrm{CuO}}_{6},$} {${\mathrm{Bi}}_{2}{\mathrm{Sr}}_{2}{\mathrm{CaCu}}_{2}{\mathrm{O}}_{8},$} {${\mathrm{HgBa}}_{2}{\mathrm{CuO}}_{4},$} and {${\mathrm{CaCuO}}_{2}$}}},\ }\href {https://doi.org/10.1103/PhysRevB.106.235150} {\bibfield  {journal} {\bibinfo  {journal} {Phys. Rev. B}\ }\textbf {\bibinfo {volume} {106}},\ \bibinfo {pages} {235150} (\bibinfo {year} {2022})}\BibitemShut {NoStop}%
\bibitem [{\citenamefont {Schmid}\ \emph {et~al.}(2023)\citenamefont {Schmid}, \citenamefont {Mor\'ee}, \citenamefont {Kaneko}, \citenamefont {Yamaji},\ and\ \citenamefont {Imada}}]{Schmid2023}%
  \BibitemOpen
  \bibfield  {author} {\bibinfo {author} {\bibfnamefont {M.~T.}\ \bibnamefont {Schmid}}, \bibinfo {author} {\bibfnamefont {J.-B.}\ \bibnamefont {Mor\'ee}}, \bibinfo {author} {\bibfnamefont {R.}~\bibnamefont {Kaneko}}, \bibinfo {author} {\bibfnamefont {Y.}~\bibnamefont {Yamaji}},\ and\ \bibinfo {author} {\bibfnamefont {M.}~\bibnamefont {Imada}},\ }\bibfield  {title} {\bibinfo {title} {{Superconductivity Studied by Solving Ab Initio Low-Energy Effective Hamiltonians for Carrier Doped ${\mathrm{CaCuO}}_{2}$, ${\mathrm{Bi}}_{2}{\mathrm{Sr}}_{2}{\mathrm{CuO}}_{6}$, ${\mathrm{Bi}}_{2}{\mathrm{Sr}}_{2}{\mathrm{CaCu}}_{2}{\mathrm{O}}_{8}$, and ${\mathrm{HgBa}}_{2}{\mathrm{CuO}}_{4}$}},\ }\href {https://doi.org/10.1103/PhysRevX.13.041036} {\bibfield  {journal} {\bibinfo  {journal} {Phys. Rev. X}\ }\textbf {\bibinfo {volume} {13}},\ \bibinfo {pages} {041036} (\bibinfo {year} {2023})}\BibitemShut {NoStop}%
\bibitem [{\citenamefont {Uemura}\ \emph {et~al.}(1989)\citenamefont {Uemura}, \citenamefont {Luke}, \citenamefont {Sternlieb}, \citenamefont {Brewer}, \citenamefont {Carolan}, \citenamefont {Hardy}, \citenamefont {Kadono}, \citenamefont {Kempton}, \citenamefont {Kiefl}, \citenamefont {Kreitzman}, \citenamefont {Mulhern}, \citenamefont {Riseman}, \citenamefont {Williams}, \citenamefont {Yang}, \citenamefont {Uchida}, \citenamefont {Takagi}, \citenamefont {Gopalakrishnan}, \citenamefont {Sleight}, \citenamefont {Subramanian}, \citenamefont {Chien}, \citenamefont {Cieplak}, \citenamefont {Xiao}, \citenamefont {Lee}, \citenamefont {Statt}, \citenamefont {Stronach}, \citenamefont {Kossler},\ and\ \citenamefont {Yu}}]{Uemura1989}%
  \BibitemOpen
  \bibfield  {author} {\bibinfo {author} {\bibfnamefont {Y.~J.}\ \bibnamefont {Uemura}}, \bibinfo {author} {\bibfnamefont {G.~M.}\ \bibnamefont {Luke}}, \bibinfo {author} {\bibfnamefont {B.~J.}\ \bibnamefont {Sternlieb}}, \bibinfo {author} {\bibfnamefont {J.~H.}\ \bibnamefont {Brewer}}, \bibinfo {author} {\bibfnamefont {J.~F.}\ \bibnamefont {Carolan}}, \bibinfo {author} {\bibfnamefont {W.~N.}\ \bibnamefont {Hardy}}, \bibinfo {author} {\bibfnamefont {R.}~\bibnamefont {Kadono}}, \bibinfo {author} {\bibfnamefont {J.~R.}\ \bibnamefont {Kempton}}, \bibinfo {author} {\bibfnamefont {R.~F.}\ \bibnamefont {Kiefl}}, \bibinfo {author} {\bibfnamefont {S.~R.}\ \bibnamefont {Kreitzman}}, \bibinfo {author} {\bibfnamefont {P.}~\bibnamefont {Mulhern}}, \bibinfo {author} {\bibfnamefont {T.~M.}\ \bibnamefont {Riseman}}, \bibinfo {author} {\bibfnamefont {D.~L.}\ \bibnamefont {Williams}}, \bibinfo {author} {\bibfnamefont {B.~X.}\ \bibnamefont {Yang}}, \bibinfo {author} {\bibfnamefont {S.}~\bibnamefont {Uchida}}, \bibinfo {author} {\bibfnamefont {H.}~\bibnamefont {Takagi}}, \bibinfo {author} {\bibfnamefont {J.}~\bibnamefont {Gopalakrishnan}}, \bibinfo {author} {\bibfnamefont {A.~W.}\ \bibnamefont {Sleight}}, \bibinfo {author} {\bibfnamefont {M.~A.}\ \bibnamefont {Subramanian}}, \bibinfo {author} {\bibfnamefont {C.~L.}\ \bibnamefont {Chien}}, \bibinfo {author} {\bibfnamefont {M.~Z.}\ \bibnamefont {Cieplak}}, \bibinfo {author} {\bibfnamefont {G.}~\bibnamefont {Xiao}}, \bibinfo {author} {\bibfnamefont {V.~Y.}\ \bibnamefont {Lee}}, \bibinfo {author} {\bibfnamefont {B.~W.}\ \bibnamefont {Statt}}, \bibinfo {author} {\bibfnamefont {C.~E.}\ \bibnamefont {Stronach}}, \bibinfo {author} {\bibfnamefont {W.~J.}\ \bibnamefont {Kossler}},\ and\ \bibinfo {author} {\bibfnamefont {X.~H.}\ \bibnamefont {Yu}},\ }\bibfield  {title} {\bibinfo {title} {Universal correlations between ${T}_{c}$ and $\frac{{n}_{s}}{{m}^{*}}$ (carrier density over effective mass) in high-${T}_{c}$ cuprate superconductors},\ }\href {https://doi.org/10.1103/PhysRevLett.62.2317} {\bibfield  {journal} {\bibinfo  {journal} {Phys. Rev. Lett.}\ }\textbf {\bibinfo {volume} {62}},\ \bibinfo {pages} {2317} (\bibinfo {year} {1989})}\BibitemShut {NoStop}%
\bibitem [{\citenamefont {Li}\ \emph {et~al.}(2019)\citenamefont {Li}, \citenamefont {Tabis}, \citenamefont {Tang}, \citenamefont {Yu}, \citenamefont {Jaroszynski}, \citenamefont {Barišić},\ and\ \citenamefont {Greven}}]{Li2019}%
  \BibitemOpen
  \bibfield  {author} {\bibinfo {author} {\bibfnamefont {Y.}~\bibnamefont {Li}}, \bibinfo {author} {\bibfnamefont {W.}~\bibnamefont {Tabis}}, \bibinfo {author} {\bibfnamefont {Y.}~\bibnamefont {Tang}}, \bibinfo {author} {\bibfnamefont {G.}~\bibnamefont {Yu}}, \bibinfo {author} {\bibfnamefont {J.}~\bibnamefont {Jaroszynski}}, \bibinfo {author} {\bibfnamefont {N.}~\bibnamefont {Barišić}},\ and\ \bibinfo {author} {\bibfnamefont {M.}~\bibnamefont {Greven}},\ }\bibfield  {title} {\bibinfo {title} {Hole pocket-driven superconductivity and its universal features in the electron-doped cuprates},\ }\href {https://doi.org/10.1126/sciadv.aap7349} {\bibfield  {journal} {\bibinfo  {journal} {Science Advances}\ }\textbf {\bibinfo {volume} {5}},\ \bibinfo {pages} {eaap7349} (\bibinfo {year} {2019})}\BibitemShut {NoStop}%
\bibitem [{\citenamefont {Murayama}\ \emph {et~al.}(1989)\citenamefont {Murayama}, \citenamefont {Mori}, \citenamefont {Yomo}, \citenamefont {Takagi}, \citenamefont {Uchida},\ and\ \citenamefont {Tokura}}]{Murayama1989}%
  \BibitemOpen
  \bibfield  {author} {\bibinfo {author} {\bibfnamefont {C.}~\bibnamefont {Murayama}}, \bibinfo {author} {\bibfnamefont {N.}~\bibnamefont {Mori}}, \bibinfo {author} {\bibfnamefont {S.}~\bibnamefont {Yomo}}, \bibinfo {author} {\bibfnamefont {H.}~\bibnamefont {Takagi}}, \bibinfo {author} {\bibfnamefont {S.}~\bibnamefont {Uchida}},\ and\ \bibinfo {author} {\bibfnamefont {Y.}~\bibnamefont {Tokura}},\ }\bibfield  {title} {\bibinfo {title} {{Anomalous Absence of Pressure Effect on Transition Temperature in the Electron-Doped Superconductor Nd$_{1.85}$Ce$_{0.15}$CuO$_{4-\delta}$}},\ }\href {https://doi.org/10.1038/339293a0} {\bibfield  {journal} {\bibinfo  {journal} {Nature}\ }\textbf {\bibinfo {volume} {339}},\ \bibinfo {pages} {293} (\bibinfo {year} {1989})}\BibitemShut {NoStop}%
\bibitem [{\citenamefont {Schirber}\ \emph {et~al.}(1989)\citenamefont {Schirber}, \citenamefont {Venturini}, \citenamefont {Morosin},\ and\ \citenamefont {Ginley}}]{Schirber1989}%
  \BibitemOpen
  \bibfield  {author} {\bibinfo {author} {\bibfnamefont {J.}~\bibnamefont {Schirber}}, \bibinfo {author} {\bibfnamefont {E.}~\bibnamefont {Venturini}}, \bibinfo {author} {\bibfnamefont {B.}~\bibnamefont {Morosin}},\ and\ \bibinfo {author} {\bibfnamefont {D.}~\bibnamefont {Ginley}},\ }\bibfield  {title} {\bibinfo {title} {{Pressure dependence of T$_c$ in Nd$_{1.85}$Ce$_{0.15}$CuO$_4$}},\ }\href {https://doi.org/10.1016/0921-4534(89)91239-2} {\bibfield  {journal} {\bibinfo  {journal} {Physica C: Superconductivity and its Applications}\ }\textbf {\bibinfo {volume} {162-164}},\ \bibinfo {pages} {745} (\bibinfo {year} {1989})}\BibitemShut {NoStop}%
\bibitem [{\citenamefont {Beille}\ \emph {et~al.}(1991)\citenamefont {Beille}, \citenamefont {Gerber}, \citenamefont {Grenet}, \citenamefont {Cyrot}, \citenamefont {Markert}, \citenamefont {Early},\ and\ \citenamefont {Maple}}]{Beille1991}%
  \BibitemOpen
  \bibfield  {author} {\bibinfo {author} {\bibfnamefont {J.}~\bibnamefont {Beille}}, \bibinfo {author} {\bibfnamefont {A.}~\bibnamefont {Gerber}}, \bibinfo {author} {\bibfnamefont {T.}~\bibnamefont {Grenet}}, \bibinfo {author} {\bibfnamefont {M.}~\bibnamefont {Cyrot}}, \bibinfo {author} {\bibfnamefont {J.}~\bibnamefont {Markert}}, \bibinfo {author} {\bibfnamefont {E.}~\bibnamefont {Early}},\ and\ \bibinfo {author} {\bibfnamefont {M.}~\bibnamefont {Maple}},\ }\bibfield  {title} {\bibinfo {title} {{Electrical transport properties and superconducting critical temperature of Ln$_{1.85}$Ce$_{0.15}$CuO$_{4-y}$ (Ln = Nd, Sm, Eu) under quasihydrostatic pressure up to 100 kbar}},\ }\href {https://doi.org/10.1016/0038-1098(91)90874-U} {\bibfield  {journal} {\bibinfo  {journal} {Solid State Communications}\ }\textbf {\bibinfo {volume} {77}},\ \bibinfo {pages} {141} (\bibinfo {year} {1991})}\BibitemShut {NoStop}%
\bibitem [{Sup()}]{Supplementary}%
  \BibitemOpen
  \href@noop {} {\bibinfo {title} {Supplemental material}},\ \bibinfo {note} {contains additional experimental details, computational methods, supporting figures, and discussions.}\BibitemShut {Stop}%
\bibitem [{\citenamefont {Takemura}\ \emph {et~al.}(2001)\citenamefont {Takemura}, \citenamefont {Sahu}, \citenamefont {Kunii},\ and\ \citenamefont {Toma}}]{Takemura2001}%
  \BibitemOpen
  \bibfield  {author} {\bibinfo {author} {\bibfnamefont {K.}~\bibnamefont {Takemura}}, \bibinfo {author} {\bibfnamefont {P.~{\relax Ch}.}\ \bibnamefont {Sahu}}, \bibinfo {author} {\bibfnamefont {Y.}~\bibnamefont {Kunii}},\ and\ \bibinfo {author} {\bibfnamefont {Y.}~\bibnamefont {Toma}},\ }\bibfield  {title} {\bibinfo {title} {Versatile gas-loading system for diamond-anvil cells},\ }\href {https://doi.org/10.1063/1.1396667} {\bibfield  {journal} {\bibinfo  {journal} {Review of Scientific Instruments}\ }\textbf {\bibinfo {volume} {72}},\ \bibinfo {pages} {3873} (\bibinfo {year} {2001})}\BibitemShut {NoStop}%
\bibitem [{\citenamefont {Toby}\ and\ \citenamefont {Von~Dreele}(2013)}]{Toby2013}%
  \BibitemOpen
  \bibfield  {author} {\bibinfo {author} {\bibfnamefont {B.~H.}\ \bibnamefont {Toby}}\ and\ \bibinfo {author} {\bibfnamefont {R.~B.}\ \bibnamefont {Von~Dreele}},\ }\bibfield  {title} {\bibinfo {title} {{GSAS-II: the genesis of a modern open-source all purpose crystallography software package}},\ }\href {https://doi.org/10.1107/S0021889813003531} {\bibfield  {journal} {\bibinfo  {journal} {Journal of Applied Crystallography}\ }\textbf {\bibinfo {volume} {46}},\ \bibinfo {pages} {544} (\bibinfo {year} {2013})}\BibitemShut {NoStop}%
\bibitem [{\citenamefont {Wilhelm}\ \emph {et~al.}(2000)\citenamefont {Wilhelm}, \citenamefont {Cros}, \citenamefont {Reny}, \citenamefont {Demazeau},\ and\ \citenamefont {Hanfland}}]{Wilhelm2000}%
  \BibitemOpen
  \bibfield  {author} {\bibinfo {author} {\bibfnamefont {H.}~\bibnamefont {Wilhelm}}, \bibinfo {author} {\bibfnamefont {C.}~\bibnamefont {Cros}}, \bibinfo {author} {\bibfnamefont {E.}~\bibnamefont {Reny}}, \bibinfo {author} {\bibfnamefont {G.}~\bibnamefont {Demazeau}},\ and\ \bibinfo {author} {\bibfnamefont {M.}~\bibnamefont {Hanfland}},\ }\bibfield  {title} {\bibinfo {title} {Pressure-{{Induced Structural Phase Transitions}} in {{$Ln_{2-x}$Nd$_x$CuO$_4$}} for {{$Ln=$}} {{La}} ($0.6\leq x \leq2$) and {{$Ln=$}} {{Pr}} ($x=0$)},\ }\href {https://doi.org/10.1006/jssc.2000.8645} {\bibfield  {journal} {\bibinfo  {journal} {Journal of Solid State Chemistry}\ }\textbf {\bibinfo {volume} {151}},\ \bibinfo {pages} {231} (\bibinfo {year} {2000})}\BibitemShut {NoStop}%
\bibitem [{\citenamefont {Wilhelm}\ \emph {et~al.}(1996)\citenamefont {Wilhelm}, \citenamefont {Cros}, \citenamefont {Arrouy},\ and\ \citenamefont {Demazeau}}]{Wilhelm1996}%
  \BibitemOpen
  \bibfield  {author} {\bibinfo {author} {\bibfnamefont {H.}~\bibnamefont {Wilhelm}}, \bibinfo {author} {\bibfnamefont {C.}~\bibnamefont {Cros}}, \bibinfo {author} {\bibfnamefont {F.}~\bibnamefont {Arrouy}},\ and\ \bibinfo {author} {\bibfnamefont {G.}~\bibnamefont {Demazeau}},\ }\bibfield  {title} {\bibinfo {title} {Pressure {{Induced Structural Transition}} in the {{Solid-Solution {{La$_{2-x}$Nd$_x$CuO$_4$}} for $x=$ 0.6, 0.7, 1.2, and 1.5}}},\ }\href {https://doi.org/10.1006/jssc.1996.0314} {\bibfield  {journal} {\bibinfo  {journal} {Journal of Solid State Chemistry}\ }\textbf {\bibinfo {volume} {126}},\ \bibinfo {pages} {88} (\bibinfo {year} {1996})}\BibitemShut {NoStop}%
\bibitem [{\citenamefont {Wilhelm}\ \emph {et~al.}(1998)\citenamefont {Wilhelm}, \citenamefont {Cros}, \citenamefont {Reny}, \citenamefont {Demazeau},\ and\ \citenamefont {Hanfland}}]{Wilhelm1998}%
  \BibitemOpen
  \bibfield  {author} {\bibinfo {author} {\bibfnamefont {H.}~\bibnamefont {Wilhelm}}, \bibinfo {author} {\bibfnamefont {C.}~\bibnamefont {Cros}}, \bibinfo {author} {\bibfnamefont {E.}~\bibnamefont {Reny}}, \bibinfo {author} {\bibfnamefont {G.}~\bibnamefont {Demazeau}},\ and\ \bibinfo {author} {\bibfnamefont {M.}~\bibnamefont {Hanfland}},\ }\bibfield  {title} {\bibinfo {title} {Influence of {{Pressure}} on the {{Crystal Structure}} of {{Nd$_2$CuO$_4$}}},\ }\href {https://doi.org/10.1039/a805886e} {\bibfield  {journal} {\bibinfo  {journal} {Journal of Materials Chemistry}\ }\textbf {\bibinfo {volume} {8}},\ \bibinfo {pages} {2729} (\bibinfo {year} {1998})}\BibitemShut {NoStop}%
\bibitem [{\citenamefont {Rotundu}\ \emph {et~al.}(2013)\citenamefont {Rotundu}, \citenamefont {Struzhkin}, \citenamefont {Somayazulu}, \citenamefont {Sinogeikin}, \citenamefont {Hemley},\ and\ \citenamefont {Greene}}]{Rotundu2013}%
  \BibitemOpen
  \bibfield  {author} {\bibinfo {author} {\bibfnamefont {C.~R.}\ \bibnamefont {Rotundu}}, \bibinfo {author} {\bibfnamefont {V.~V.}\ \bibnamefont {Struzhkin}}, \bibinfo {author} {\bibfnamefont {M.~S.}\ \bibnamefont {Somayazulu}}, \bibinfo {author} {\bibfnamefont {S.}~\bibnamefont {Sinogeikin}}, \bibinfo {author} {\bibfnamefont {R.~J.}\ \bibnamefont {Hemley}},\ and\ \bibinfo {author} {\bibfnamefont {R.~L.}\ \bibnamefont {Greene}},\ }\bibfield  {title} {\bibinfo {title} {{High-Pressure Effects on Single Crystals of Electron-Doped Pr$_{2-x}$Ce$_x$CuO$_4$}},\ }\href {https://doi.org/10.1103/PhysRevB.87.024506} {\bibfield  {journal} {\bibinfo  {journal} {Physical Review B}\ }\textbf {\bibinfo {volume} {87}},\ \bibinfo {pages} {024506} (\bibinfo {year} {2013})}\BibitemShut {NoStop}%
\bibitem [{\citenamefont {Coleman}\ and\ \citenamefont {Schofield}(2005)}]{Coleman2005}%
  \BibitemOpen
  \bibfield  {author} {\bibinfo {author} {\bibfnamefont {P.}~\bibnamefont {Coleman}}\ and\ \bibinfo {author} {\bibfnamefont {A.~J.}\ \bibnamefont {Schofield}},\ }\bibfield  {title} {\bibinfo {title} {Quantum criticality},\ }\href {https://doi.org/10.1038/nature03279} {\bibfield  {journal} {\bibinfo  {journal} {Nature}\ }\textbf {\bibinfo {volume} {433}},\ \bibinfo {pages} {226} (\bibinfo {year} {2005})}\BibitemShut {NoStop}%
\bibitem [{\citenamefont {Broun}(2008)}]{Broun2008}%
  \BibitemOpen
  \bibfield  {author} {\bibinfo {author} {\bibfnamefont {D.~M.}\ \bibnamefont {Broun}},\ }\bibfield  {title} {\bibinfo {title} {What lies beneath the dome?},\ }\href {https://doi.org/10.1038/nphys909} {\bibfield  {journal} {\bibinfo  {journal} {Nature Physics}\ }\textbf {\bibinfo {volume} {4}},\ \bibinfo {pages} {170} (\bibinfo {year} {2008})}\BibitemShut {NoStop}%
\bibitem [{\citenamefont {Mor\'ee}\ and\ \citenamefont {Amadon}(2018)}]{Moree2018}%
  \BibitemOpen
  \bibfield  {author} {\bibinfo {author} {\bibfnamefont {J.-B.}\ \bibnamefont {Mor\'ee}}\ and\ \bibinfo {author} {\bibfnamefont {B.}~\bibnamefont {Amadon}},\ }\bibfield  {title} {\bibinfo {title} {First-principles calculation of coulomb interaction parameters for lanthanides: Role of self-consistence and screening processes},\ }\href {https://doi.org/10.1103/PhysRevB.98.205101} {\bibfield  {journal} {\bibinfo  {journal} {Phys. Rev. B}\ }\textbf {\bibinfo {volume} {98}},\ \bibinfo {pages} {205101} (\bibinfo {year} {2018})}\BibitemShut {NoStop}%
\end{thebibliography}%

\end{document}